\documentclass[a4paper,11pt]{article}
\newif\ifjhepsty
\IfFileExists{jheppub.sty}{\jhepstytrue}{\jhepstyfalse}
\ifjhepsty
  \usepackage{jheppub}
\else
  \usepackage[margin=2.6cm]{geometry}
  \usepackage{authblk}
  \makeatletter
  \newcommand{\emailAdd}[1]{\gdef\@jemail{#1}}
  \newcommand{\affiliation}[1]{\affil{#1}}
  \newcommand{\keywords}[1]{\gdef\@jkeys{#1}}
  \renewcommand{\abstract}[1]{\gdef\@jabs{#1}}
  \newcommand{\acknowledgments}{\section*{Acknowledgments}}
  \let\@jmaketitle\maketitle
  \renewcommand{\maketitle}{\@jmaketitle
    \begin{center}\small\texttt{\@jemail}\end{center}
    \begin{quote}\small\textbf{Abstract.} \@jabs\par\medskip
    \raggedright\textbf{Keywords:} \@jkeys\par\end{quote}
    \clearpage\tableofcontents\bigskip}
  \makeatother
\fi
\usepackage{amsmath,amssymb,mathtools,bm,booktabs,enumitem}
\usepackage[T1]{fontenc}
\usepackage{lmodern}
\usepackage{xcolor}
\ifjhepsty
  \hypersetup{colorlinks=true,linkcolor=blue,citecolor=blue,urlcolor=blue}
\else
  \usepackage[colorlinks=true,linkcolor=blue,citecolor=blue,urlcolor=blue]{hyperref}
  \date{}
\fi
\newcommand{\wh}{\widehat\omega}
\newcommand{\Res}{\operatorname{Res}}
\allowdisplaybreaks[3]

\newcommand{\dd}{\mathrm d}
\newcommand{\rs}{r_s}
\newcommand{\order}{\mathcal O}
\newcommand{\lev}{\lambda_{\rm ev}}
\newcommand{\lodd}{\lambda_{\rm odd}}

\newcommand{\Li}{\mathrm{Li}_2}

\title{Horizon and bulk in the dynamical tidal response of black holes in cubic gravity}
\author{Edilberto O. Silva}
\affiliation{Programa de P\'os-Gradua\c c\~ao em F\'{\i}sica \& Coordena\c c\~ao do Curso de F\'{\i}sica -- Bacharelado, Universidade Federal do Maranh\~{a}o, 65085-580 S\~{a}o Lu\'{\i}s, Maranh\~{a}o, Brazil}
\emailAdd{edilberto.silva@ufma.br}

\abstract{%
For a Schwarzschild black hole, horizon absorption fixes the leading
logarithmic running of the polar tidal response. We show how this
relation changes in four-dimensional gravity with a parity-even cubic
Weyl interaction. The ingoing exponent in units of the horizon radius
is unchanged, yet the electric quadrupole acquires a contribution to
the logarithm from the exterior radial equation. We calculate this
contribution both from metric perturbations and by integrating the
static master equation outside the horizon. Normalizing the ratio of
running to dissipation with the surface gravity removes its dependence
on the choice of length unit. We derive a criterion for equality in a
single channel and verify it for every Schwarzschild polar multipole in
general relativity. We also compute the octupolar and hexadecapolar
dissipation numbers and test the stationary quadrupolar response at
linear order in spin. For the parity-odd interaction, we obtain the
frequency-dependent magnetic response to an electric tide and establish
static quadrupolar reciprocity using the Weyl tensor.}

\begin{document}
\maketitle
\ifjhepsty\flushbottom\fi

\section{Introduction}
\label{sec:intro}

An external tidal field deforms a compact object and changes the phase of the gravitational waves
emitted during inspiral. In the worldline effective field theory (EFT)~\cite{GoldbergerRothstein2006,Porto2016},
finite-size operators encode this response. In black-hole perturbation theory, one compares the
decaying and growing branches of a perturbation in the region where the near-zone and external
solutions overlap~\cite{FlanaganHinderer2008,Hinderer2008}. For a recent review, see
Ref.~\cite{RodriguezSantoniSolomon2026}. In four-dimensional general relativity (GR), the static Love
numbers of a Schwarzschild black hole vanish~\cite{BinningtonPoisson2009,
DamourNagar2009,KolSmolkin2012,HuiJoycePencoSantoniSolomon2021,Chia2021,LeTiecCasalsFranzin2021,
CharalambousDubovskyIvanov2021,HuiEtAl2022,BenAchourEtAl2022}.
At finite frequency the response has a dissipative part associated with horizon
absorption~\cite{Poisson2004,Chia2021}
and a conservative part that runs logarithmically~\cite{SakethZhouIvanov2023,Combaluzier2025,ChakrabortyEtAl2026,
KobayashiMST2026,GarciaSaenz2026,McLoughlinSolon2026}.

Does absorption at the horizon determine the leading conservative logarithm?
For a Schwarzschild black hole the two coefficients coincide when the frequency
is measured in units of the inverse horizon radius~\cite{Combaluzier2025}.
Solon's closed-form Schwarzschild response separates horizon absorption,
near-zone running and the effect of long-range propagation~\cite{Solon2026}.
The absorption amplitude and the first near-zone logarithm enter at different orders in frequency.
In the scalar problem, the polynomial form of the static solution ties the
logarithm to a single horizon pole~\cite{Giataganas2026}. A useful test is
therefore to change the exterior equation while keeping the ingoing index
fixed. Cubic curvature operators provide such a test. They modify the background
and its perturbations~\cite{EndlichEtAl2017,CardosoEtAl2018,SennettEtAl2020,CanoEtAl2022}
and generate a static tidal response~\cite{BarbosaEtAl2025,Cano2025}.

Two independent cubic Weyl invariants contribute in four-dimensional vacuum
gravity, one even and one odd under parity. Cano computed the static electric,
magnetic and mixed Love numbers and their beta functions using the modified
Teukolsky equation~\cite{Cano2025}. A metric derivation of the parity-even
static running is available for general multipoles~\cite{Silva2026static}.
Related work has connected static Love numbers to worldline Wilson
coefficients~\cite{WangLehnerMicolSturani2026} and incorporated them into
waveforms~\cite{CanoFucitoMoralesRuiperez2026,YangKhera2026}. Other examples
of static running appear in
Refs.~\cite{BarbosaEtAl2025,GarciaSaenzLin2026,NoumiWong2026,EmparanLehnerTrezzi2026}.
Parametrized potentials give a systematic approach to
dissipation~\cite{Kobayashi2025}. The frequency-dependent response has also
been studied in GR~\cite{Combaluzier2025,ChakrabortyEtAl2026,KobayashiMST2026}
and for regular black holes~\cite{BhattacharyyaKumarKumar2026}.

Garcia-Saenz derived a residue formula for the leading dynamical logarithm
when the static solution has no logarithmic running~\cite{GarciaSaenz2026}.
In that framework a reduction to a sum over horizons requires additional
conditions on the static field and the radial weight. We use the solution
regular at the future horizon to evaluate the logarithm for the cubic
polar quadrupole. We relate the horizon term to absorption and calculate the
part of the logarithm that remains after subtracting this term.

Our comparison concerns the fractional shifts of absorption and
running for the same applied tide. The response is linear in the tide
throughout. The cubic interaction refers to the curvature in the action.

We set $G=c=1$ and work to first order in each cubic coupling. We write
$\rs=2M_0$ for the horizon radius, $M$ for the ADM mass, $x=r/\rs$,
$\wh=\omega\rs$ and $\epsilon=\lev/\rs^4$. In the nonrotating polar
quadrupole, let $F_2$ multiply $i\wh$ and $\beta_2^{\rm dyn}$ multiply
$\wh^2\log(r/r_0)$ in the response. Our main result is
\begin{equation}
 \frac{\beta_2^{\rm dyn}}{F_2}
 =\frac{1-794\epsilon}{1-74\epsilon}+\order(\epsilon^2)
 =1-720\epsilon+\order(\epsilon^2).
 \label{eq:mainratio}
\end{equation}
Here $\rs$ is the areal horizon radius in the Weyl representation.
Since $2\kappa_H\rs=1+\order(\epsilon^2)$, the ingoing index keeps its GR
value in these units. The difference $-720\epsilon$ is the exterior
contribution in units of the GR logarithm. We retain only the linear
term in the quotient. The combination
$\mathcal C_2=2\kappa_H\rs\,\beta_2^{\rm dyn}/F_2$ gives the same result
even if the length used to define the dimensionless frequency changes
(section~\ref{sec:running-dissipation}).

Sections~\ref{sec:static}--\ref{sec:dynlove} derive both coefficients from the
metric. Section~\ref{sec:running-dissipation} recovers their difference from
the master equation and relates our normalization to that of
Ref.~\cite{GarciaSaenz2026}. Section~\ref{sec:odd-mixing} treats parity mixing.
Section~\ref{sec:rotation} tests the response to a stationary tide at
linear order in spin. Section~\ref{sec:gw-phase} identifies the orders
at which these effects enter a nonspinning inspiral. Table~\ref{tab:summary}
summarizes the response coefficients.

\begin{table}[t]
\centering\small\setlength{\tabcolsep}{3pt}
\renewcommand{\arraystretch}{1.24}
\begin{tabular*}{\linewidth}{@{\extracolsep{\fill}}lll@{}}
\toprule
Polar response & Dimensionless & Multiplied by $\rs^{2\ell+1}$, in ADM units\\
\midrule
$i\wh F_2$ & $\frac{i\wh}{30}(1-74\epsilon)$ & $\frac{32}{15}i\omega M^6(1-86\epsilon)$\\
$i\wh F_3$ & $\frac{i\wh}{840}(1-99.416\epsilon)$ & $\frac{32}{105}i\omega M^8(1-115.416\epsilon)$\\
$i\wh F_4$ & $\frac{i\wh}{17640}(1-125.462\epsilon)$ & $\frac{128}{2205}i\omega M^{10}(1-145.462\epsilon)$\\
$\dd\lambda_2/\dd\log r$ & $\frac{\wh^2}{30}(1-794\epsilon)$ & $\frac{64}{15}(M\omega)^2M^5(1-808\epsilon)$\\
$\beta_\lambda$ in $\mathrm{Riem}^3$ & $\frac{\wh^2}{30}(1-1650\epsilon)$ & $\frac{64}{15}(M\omega)^2 M^5(1-1664\epsilon)$\\
$\lambda_2^{\rm rot}$ & $-\frac{ima}{30}(1-70\epsilon)$ & $-\frac{8}{15}im\chi M^5(1-76\epsilon)$\\
\midrule
\multicolumn{3}{@{}l}{Dimensionless cross responses}\\
\midrule
$k_2^{EB}(0)=k_2^{BE}(0)$ & \multicolumn{2}{l}{$-24\,\lodd/M^4$ \quad (static Weyl amplitudes)}\\
$k_2^{EB}(\omega)/k_2^{EB}(0)$ &\multicolumn{2}{l}{$1-i\omega M/5-\frac{12}{5}(\omega M)^2\log(r/r_0)+\dots$}\\
$E_2\to B_3$, $m=0$ &\multicolumn{2}{l}{$-\frac{328}{21}\epsilon a=-\frac{41}{84}\chi\,\lev/M^4$ \quad (radial coefficient)}\\
\bottomrule
\end{tabular*}
\caption{Responses through first order in the couplings. The upper block uses
a common Weyl-frame length $\rs$ and $\epsilon=\lev/\rs^4=\lev/(16M^4)$
to this accuracy, including the row for $\mathrm{Riem}^3$. The rows for the running include the frequency factor. In the lower block the first superscript
denotes the applied tide. The ellipsis includes a finite second-order term. The last row uses
the metric convention of section~\ref{sec:rotation}.}
\label{tab:summary}
\end{table}

\section{Cubic effective theory, background and conventions}
\label{sec:setup}
We use the areal coordinate and hold the horizon radius fixed in solving
the field equations. We convert the response to fixed ADM mass at the end.
The background follows Ref.~\cite{Silva2026static}.

\subsection{Action and background}

We supplement the Einstein--Hilbert action by the two independent cubic
operators that remain after field redefinitions in four-dimensional vacuum
gravity. Choosing a basis of Weyl invariants, we write
\begin{equation}
 S=\frac{1}{16\pi}\int\dd^4x\sqrt{-g}\,\Big[R+\lev\,C_{ab}{}^{cd}C_{cd}{}^{ef}C_{ef}{}^{ab}
 +\lodd\,C_{ab}{}^{cd}C_{cd}{}^{ef}\tilde C_{ef}{}^{ab}\Big],
 \qquad \tilde C_{abcd}=\tfrac12\epsilon_{ab}{}^{ef}C_{efcd},
 \label{eq:action}
\end{equation}
with $\epsilon_{tr\theta\phi}=+\sqrt{-g}$. We parametrize the couplings as
\begin{equation}
 \lev=\epsilon\,\rs^4,\qquad \lodd=\epsilon_o\,\rs^4,\qquad \frac{\lev}{M^4}=16\epsilon,\qquad\frac{\lodd}{M^4}=16\epsilon_o,
 \label{eq:couplings}
\end{equation}
and treat both couplings as EFT corrections at first order, using the lower-order equations to remove higher derivatives.
The $C^3$ contraction agrees with $R_{ab}{}^{cd}R_{cd}{}^{ef}R_{ef}{}^{ab}$ on Ricci-flat backgrounds. Off shell, the two
differ by Ricci terms, and this difference matters for finite response coefficients (section~\ref{sec:scheme}).

The parity-odd term vanishes on the Schwarzschild geometry, whereas the parity-even term corrects it. In the areal gauge,
the corrected metric is
\begin{equation}
 \dd s^2=-A\,\dd t^2+\frac{\dd r^2}{B}+r^2\dd\Omega^2,\qquad A=f\,[1+\epsilon\,a_1(x)],\quad B=f\,[1+\epsilon\,b_1(x)],\quad
 f=1-\frac1x,
 \label{eq:background}
\end{equation}
with
\begin{equation}
 a_1=-2\sum_{n=1}^{5}x^{-n}+4x^{-6},\qquad b_1=-2\sum_{n=1}^{5}x^{-n}+16x^{-6}.
 \label{eq:ab}
\end{equation}
We keep the horizon at $x=1$ and normalize the asymptotic time coordinate
so that $A(\infty)=1$. The $1/r$ term then fixes the ADM mass,
\begin{equation}
 M=M_0(1+2\epsilon).
 \label{eq:Madm}
\end{equation}
The horizon values $a_1(1)=-6$ and $b_1(1)=6$ give
$2\kappa_H\rs=\rs\sqrt{A'(\rs)B'(\rs)}=1+\order(\epsilon^2)$,
where the derivatives are with respect to $r$. Integrating
$\dd r_*/\dd r=(AB)^{-1/2}$ gives the tortoise coordinate
\begin{equation}
 \frac{r_*}{\rs}=x+\log(x-1)+\epsilon\Big[2\log x-\frac{24x^3+18x^2+16x+15}{6x^4}\Big].
 \label{eq:tortoise}
\end{equation}

\subsection{Perturbations}

We decompose the metric perturbation in tensor spherical harmonics and separate it into polar (even) and axial (odd)
sectors. The two sectors decouple in the parity-even theory but are mixed by the parity-odd operator, as discussed in
section~\ref{sec:odd-mixing}. Polar perturbations are written in the Regge--Wheeler
gauge~\cite{ReggeWheeler1957,Zerilli1970,Moncrief1974,MartelPoisson2005}, with harmonic dependence
$e^{-i\omega t}Y_{\ell m}$, as
\begin{equation}
 h_{tt}=-A\,H_0Y,\qquad h_{tr}=H_1Y,\qquad h_{rr}=\frac{H_2}{B}Y,\qquad h_{AB}=r^2K\,\Omega_{AB}Y,
 \label{eq:polar}
\end{equation}
and axial perturbations as $h_{tA}=h_0\,\epsilon_A{}^B\partial_BY$ and $h_{rA}=h_1\,\epsilon_A{}^B\partial_BY$. In the static
sector, we use the parametrization of section~\ref{sec:static}. We derived the linearized field equations of
\eqref{eq:action} independently and checked them on the background, where $C^3|_{\rm Schw}=12\rs^3/r^9$.

\subsection{Response and boundary conditions}
\label{sec:response-def}

We compare the growing and decaying parts of the solution regular at the
future horizon. At large $x$ we write
\begin{equation}
 H_0\simeq \mathcal A_E(r)\big[x^\ell+\dots\big]+\mathcal A_Q(r)\big[x^{-\ell-1}+\dots\big],
 \label{eq:towers}
\end{equation}
and similarly for $K$. We define the response measured at the radius $r$ as the dimensionless ratio
\begin{equation}
 \lambda_\ell(r)=\frac{\mathcal A_Q(r)}{\mathcal A_E(r)},
 \qquad
 H_0\propto r^\ell\Big[1+\lambda_\ell\Big(\frac{\rs}{r}\Big)^{2\ell+1}+\dots\Big],
 \label{eq:lambda-def}
\end{equation}
where the small-frequency expansion is taken in the overlap region
$1\ll x\ll1/|\wh|$. A scale derivative below acts on the coefficients
of this expansion with the reference scale $r_0$ fixed. We first expand
in $\wh$ and then compare radial powers and logarithms. The large-$x$
series is never used as a radiation condition at fixed frequency.
For the quadrupole, the definition $H_0\propto r^2[1+2k_2(M/r)^5+\dots]$ gives
\begin{equation}
 k_2=\tfrac12(\rs/M)^5\lambda_2=16(1-10\epsilon)\lambda_2+\order(\epsilon^2).
 \label{eq:convert}
\end{equation}
The factor $16$ alone suffices for the static term, which starts at first order in the coupling.
A frequency-dependent GR response also contributes to the conversion at this order.
For a quadrupole with no static running we write
\[
 \lambda_2=\lambda^{(0)}_2+i\wh F_2+
 \wh^2\big[\lambda^{(2)}_2+\beta^{\rm dyn}_2\log(r/r_0)\big]+\dots .
\]
The real local terms in the nonrotating polar problem leave the dissipative coefficient
$F_\ell$ unambiguous. For the higher multipoles we allow the static response itself to run.

We impose regularity in the ingoing chart $v=t+r_*$ by transforming the perturbation and including
the phase $e^{i\omega r_*}$. In the nonrotating parity-even problem the equations for $(H_0,H_2,K)$
involve $\omega^2$ and $\omega H_1$. The retarded solution has $H_1=\wh h+\order(\wh^2)$ in
dimensionless variables. Thus the first-order correction to the three other fields satisfies
the homogeneous static equations. Once the applied tide is fixed, the only freedom is the
admixture of the solution singular at the horizon.

\section{Static polar perturbations}
\label{sec:static}

The static system of Ref.~\cite{Silva2026static} keeps $L=\ell(\ell+1)$
symbolic. We give the radial equations needed here and collect their sources
in appendix~\ref{app:static}. In GR the polar field $H$ obeys a single
second-order equation. The angular field $K$ follows algebraically,
\begin{equation}
 \begin{gathered}
 r(r-\rs)H''+(2r-\rs)H'-\Big[L+\frac{\rs^2}{r(r-\rs)}\Big]H=0,\\
 K_{\rm GR}[H]=\frac{[(L-2)r^2-(L-4)r\rs-\rs^2]H}{(L-2)r(r-\rs)}+\frac{\rs H'}{L-2}.
 \end{gathered}
 \label{eq:GRtide}
\end{equation}
Primes in \eqref{eq:GRtide} denote $r$ derivatives. Below we differentiate radial functions
of $x$ with respect to $x$ unless indicated otherwise. The regular branch is
$H_{P,\ell}=P_\ell^2(2x-1)$ with $P_2^2(z)=3(1-z^2)$. The decaying branch is proportional to
$Q_\ell^2(2x-1)$, with its normalization specified below. At $\order(\epsilon)$,
we write $H_0=-H+\epsilon X_0$, $H_2=H+\epsilon X_2$ and
$K=K_{\rm GR}[H]+\epsilon X_K$. The order-reduced equations then close on $\bm X=(X_0,X_K)^T$,
\begin{equation}
 \bm X'=M_L(x)\bm X+\bm s_H H+\bm s_{H'}H',\qquad
 M_L=\begin{pmatrix}\dfrac{(2-L)x^2+(L-4)x+1}{x(x-1)}&2-L\\[2mm]\dfrac{(L-2)x+2}{x}&L-2\end{pmatrix},
 \label{eq:firstorder}
\end{equation}
with rational sources, while $X_2$ is determined algebraically. Eliminating $X_K$ gives the GR tidal operator acting on
$X_0$, with a source $j_H H+j_{H'}H'$ (appendix~\ref{app:static}). At this order, therefore, the cubic interaction acts as a
source in the $P_\ell^2$--$Q_\ell^2$ basis and adds no homogeneous mode. Horizon regularity leaves one free datum, which
only rescales the applied tide. We shall use two facts from Ref.~\cite{Silva2026static}. First, the static response at
$\ell=2$ does not run, because the static logarithm carries a factor $L-6$. Second, for $\ell\ge3$, the static solution
regular at the horizon already contains $\log x$ and $\Li(1-x)$.

For $\ell=2$, we have $H=-12x(x-1)$ and $K_{\rm GR}=-6(2x^2-1)$, and the solution regular at the horizon with no added
growing tide is~\cite{Silva2026static}
\begin{equation}
 X_0=-24x+\frac{192}{x^3}+\frac{144}{x^4}-\frac{456}{x^5},\quad
 X_K=24-\frac{480}{x^3}-\frac{492}{x^4}+\frac{864}{x^5},\quad
 X_2=24x-\frac{480}{x^3}+\frac{3312}{x^4}-\frac{3000}{x^5}.
 \label{eq:quadrupole}
\end{equation}
In Refs.~\cite{Silva2026fixed,Silva2026static}, the unit decaying
spatial branch starts at $x^{-3}/5$. Thus the coefficient $-480\epsilon$
of $K$ corresponds to $-2400\epsilon$ units of that branch. Dividing
instead by the leading coefficient $-12$ of $K$ gives $40\epsilon$.
The temporal field gives $192\epsilon/12=16\epsilon$. The power
$x^{-3}$ is shared with the growing solution at integer $\ell=2$.
Section~\ref{sec:scheme} explains how the choice of local terms enters the
comparison with the canonical $k_2$ of Ref.~\cite{Cano2025}.

\section{Tidal dissipation at linear order in frequency}
\label{sec:dissipation}

At linear order in frequency, the ingoing condition selects an admixture of the
singular static solution. This admixture fixes the dissipation number. We evaluate
it directly for the quadrupole and by a Wronskian method for $\ell=3,4$.

\subsection{Horizon condition}

Let $P$ and $Q$ denote the static solutions that are regular and singular at the horizon, respectively, and write the
latter as
$K_Q=s\,\log(x-1)\,K_P+(\text{terms without }\log(x-1))$. With $K=K_P+c_1\,\omega\,K_Q$, the condition that
$K\,e^{i\omega r_*}$ be analytic at $x=1$ gives, at $\order(\omega)$, $c_1=-i\rs/s$. If $K_P\simeq A_P\,x^\ell$ and if, after
the growing piece proportional to $K_P$ is removed, $K_Q\simeq B_Q\,x^{-\ell-1}$, then
\begin{equation}
 F_\ell=-\frac{B_Q}{s\,A_P}.
 \label{eq:Fdiss}
\end{equation}
Rescalings of $P$ or $Q$ cancel from this expression. Adding $\epsilon b Q_{\rm GR}$
to $Q$ rescales both $s$ and $B_Q$ by $1+\epsilon b$. An added regular solution is removed
with the growing part. In GR this gives $1/30$, $1/840$ and $1/17640$ for $\ell=2,3,4$,
in agreement with $(\ell-2)!(\ell+2)!(\ell!)^2/[(2\ell)!(2\ell+1)!]$~\cite{Poisson2004,Chia2021}.

\subsection{Quadrupole}
\label{sec:singularquad}

For the quadrupole, the static solutions contain only rational functions
and logarithms. The singular GR solution in our normalization is
\begin{equation}
 H_Q=\frac{-12x^4+30x^3-22x^2+3x+1}{24x(x-1)^2}+\frac{x}{2}\big[-x\log(x-1)+(x-1)\log x+\log(x-1)\big],
\end{equation}
with Wronskian $W[H_P,H_Q]=1/[x(x-1)]$. For the angular component $K_Q$ of this
singular branch, variation of parameters gives the first-order correction
\begin{align}
 X_K^Q&=R_1(x)\big[\log x-\log(x-1)\big]+R_0(x),\qquad R_1=\frac{150x^7-79x^5+80x^2+82x-144}{4x^5},\\
 R_0&=\frac{30x^9-2250x^8-1140x^7+435x^6+30x^5-54x^4-1275x^3-1908x^2+1070x+300}{60x^7}.
\end{align}
The coefficient of $\log(x-1)$ in $K_Q=K_{\rm GR}[H_Q]+\epsilon X_K^Q$ is exactly proportional to the full regular
solution, that is,
\begin{equation}
 \big[K_Q\big]_{\log(x-1)}=s\,\big(K_P^{\rm GR}+\epsilon X_K^P\big),\qquad s=\frac1{24}(1+75\epsilon).
\end{equation}
The logarithm reproduces even the $x^{-3}$, $x^{-4}$ and $x^{-5}$ terms of the regular
solution~\eqref{eq:quadrupole}. At large distance the full singular branch has the expansion
\[
 K_Q=-\frac{\epsilon}{24}K_P^{\rm GR}+\frac{1+\epsilon}{60}\,x^{-3}+\order(x^{-4}).
\]
Removing the growing part leaves $B_Q=(1+\epsilon)/60$, while $A_P=-12$ has no linear shift.
Equation~\eqref{eq:Fdiss} then gives
\begin{equation}
 \begin{gathered}
 F_2=\frac{1}{30}\,(1-74\,\epsilon),\\
 \lambda_2\supset i\omega\rs F_2\ \Longleftrightarrow\ i\omega\rs^6F_2=\frac{32}{15}\,i\omega M^6(1-86\epsilon)
 =\frac{32}{15}\,i\omega M^6\Big(1-\frac{43}{8}\frac{\lev}{M^4}\Big).
 \end{gathered}
 \label{eq:F2}
\end{equation}
At fixed ADM mass and applied tide, a small positive $\lev$ reduces the
leading electric heating coefficient. Extrapolating \eqref{eq:F2} to a
sign change would exceed the accuracy of the linear approximation.

The full time-dependent equations provide a check on the horizon condition
used in this derivation. We set $\rs=1$ in the radial functions, so that
$\omega$ stands for $\wh$, and retain $H_1$ in the first-order field equations. The $tr$ constraint gives $H_1=\omega h(x)+\order(\omega^2)$, with
\begin{equation}
 \begin{split}
 h={}&\frac{i\,x(8x^3-6x^2-6x+3)}{x-1}\\&+\epsilon\,\frac{2i(2x^8-10x^7+5x^6-x^5-385x^4+661x^3-222x^2-57x+12)}{x^5(x-1)}.
 \end{split}
\end{equation}
This solution satisfies the remaining field equations. In ingoing coordinates
the radial components are
$h_{vv}=-AH_0$, $h_{vr}=H_1+\sqrt{A/B}\,H_0$ and
$h_{rr}=(H_2-H_0)/B-2H_1/\sqrt{AB}$, up to the common factor $e^{i\omega r_*}$.
After including this factor we impose analyticity at $x=1$. The thirteen
coefficient conditions from $K$, $h_{vr}$ and $h_{rr}$ agree on
$c_1/\rs=-24i+1800i\epsilon=-i/s$. The $vv$ regularity condition at leading order
provides a separate check of the GR value.

\subsection{Octupole and hexadecapole}

For $\ell=3,4$, the regular static solution contains $\log x$ and $\Li(1-x)$.
We can obtain the absorption coefficient directly from a Wronskian.
The field $\Phi=-H_0$ satisfies $\Phi''+p\Phi'+q\Phi=0$ with
$p=(2x-1)/[x(x-1)]+\epsilon j_{H'}$. The angular field $K$ is a
local linear combination of $\Phi$ and $\Phi'$. It has the same
logarithmic admixture at the horizon and the same leading amplitudes
at infinity. Normalize the singular branch by
$Q_h=P\log(x-1)+(\text{Laurent series})$. Abel's identity gives
$W[P,Q_h]=C(1-\epsilon J)/[x(x-1)]$, where $J'=j_{H'}$
and $J(\infty)=0$. Let $A$ be the growing coefficient of $P$ and
$B$ the decaying coefficient of $Q_h$ after subtracting its growing
part. Then $x^2W\to-(2\ell+1)AB$ and
\begin{equation}
 F_\ell=\frac{C}{(2\ell+1)A^2},
\end{equation}
where the near-horizon series fixes $C$ once the normalization of $J$ is specified.
This formula reproduces
$F_2$ (with $C=24-1776\epsilon$ and $A=-12$) and gives
\begin{align}
 F_3&=\frac{1}{840}\Big[1+\big(663138-67200\pi^2\big)\epsilon\Big]=\frac{1}{840}(1-99.416\,\epsilon),\\
 F_4&=\frac{1}{17640}\Big[1+\big(27855846-2822400\pi^2\big)\epsilon\Big]=\frac{1}{17640}(1-125.462\,\epsilon).
\end{align}
In ADM units, the relative corrections are $-86\epsilon$, $-115.416\,\epsilon$ and $-145.462\,\epsilon$ for $\ell=2,3,4$,
that is, $-5.375$, $-7.213$ and $-9.091$ in units of $\lev/M^4$. The factor $\pi^2$ is a connection constant between the
horizon and infinity, which comes from $\Li(1-x)\to-\pi^2/6-\tfrac12\log^2x$. It is absent for $\ell=2$, where the regular
solution is rational. The dissipation number itself carries no logarithm.
For $\ell=3,4$, the ingoing-component test with the regular solutions fixes the admixture
of $Q_h$ to $-i\wh$ through first order in $\epsilon$ in the unit-logarithm normalization.
The logarithms of $K$, $h_{vr}$ and $h_{rr}$ give the same result, consistent with $h_{vv}$.

An independent check of all three dissipation numbers follows from the
parametrized radial equation. In units $\rs=1$, Ref.~\cite{Kobayashi2025}
writes this equation as
$[(f\,\dd/\dd x)^2+\omega^2/Z^2-f(V_{\rm Z}+\epsilon\,\delta V_\ell)]\psi=0$.
Here $\delta V_\ell=\sum_j\alpha_j x^{-j}$ denotes the correction per unit $\epsilon$.
Appendix~\ref{app:master} gives the potentials derived from the field equations, with $Z(1)=1$.
For GR solutions with unit leading coefficients at infinity, the fractional shift is
\begin{equation}
 \frac{\delta N}{N}=-\frac{2\epsilon}{2\ell+1}
 \int_1^\infty \Psi_{\rm dec}\Psi_{\rm reg}\,\delta V_\ell\,\dd x
 =\epsilon\sum_j\alpha_j e_j .
\end{equation}
The kernel reproduces the tabulated $e_3,\ldots,e_9$ for $\ell=2$.
Integration of the full potentials gives $-74$, $-99.4157532$ and $-125.4616346$
per unit $\epsilon$ for $\ell=2,3,4$, in agreement with the Wronskian calculation.
For $\ell=2$, the order-four pole at $x=-3/4$ produces alternating coefficients with
large intermediate values. The partial sums through $j=9$ and $15$ are $-1219.62$ and $-789.65$,
respectively. The series converges on $x\ge1$, but these low-order truncations are inaccurate.

\section{Dynamical Love number at second order in frequency}
\label{sec:dynlove}

At second order in frequency we seek the coefficient of $\log r$ in the
conservative response. The tidal field also contains logarithms, which must
be removed before the response can be read off. We carry out this subtraction
in two metric components and examine how the separate terms change with
the basis of cubic operators.

\subsection{Solution}

For the axisymmetric quadrupole our angular projection gives fifteen radial
equations in the polar sector. In twelve of them $H_1$ enters only through
terms proportional to $\omega H_1$ or its radial derivatives. These twelve
determine the second-order fields once the first-order constraint has fixed
$h$ in $H_1=\omega h+\dots$. The count refers to projected equations, some
of which are related by the field identities. Setting $\rs=1$, we expand
each of these twelve equations as $E_0+\omega E_1+\omega^2E_2+\dots$ and
write the retarded solution as
\begin{equation}
 S=P+c_1\,\omega\,Q+\omega^2\big(Y+c_2\,Q\big)+\order(\omega^3),\qquad H_1=\omega\,h+\order(\omega^2),
\end{equation}
where $S=(H_0,H_2,K)$ and $Y$ is a particular solution of $E_0[Y]=-E_1[h]-E_2[P]$.
Here $Q$ is the unshifted singular solution of section~\ref{sec:singularquad}.
We remove its growing part when forming the response ratio.
Solving order by order in $\epsilon$, we obtain a particular solution of the form
$Y_F=\sum_{m,k} c_{F,k,m}\,x^k m(x)/[x^{10}(x-1)^3]$ with
\[
 m\in\{1,\log x,\log(x-1),\log^2x,\log x\log(x-1),\log^2(x-1),\Li(1-x)\}.
\]
The two logarithm--dilogarithm products and the explicit $\pi^2$ term
in the larger trial basis of the extended calculation have zero
coefficients in this particular solution.
Even the GR solution requires a dilogarithm (appendix~\ref{app:formulas}).
For the particular solution and the normalization of $Q$ used here, analyticity of
$K e^{i\omega r_*}$ fixes
\begin{equation}
 c_2=\frac{428}{35}-\frac{29548}{35}\,\epsilon ,
\end{equation}
and the $\log^2(x-1)$ terms cancel. The replacement $Y\to Y+\alpha Q$
shifts $c_2\to c_2-\alpha$ and leaves the retarded field unchanged.

\subsection{Logarithms at large distance}

The applied tide itself acquires a logarithm at second order in frequency.
Through order $x$ in the large-distance expansion, the logarithmic part of
$Y$ is $-\tfrac{107}{210}(1+4\epsilon)P\log x$.
The resulting factor in the applied field is
$1-\tfrac{214}{105}(M\omega)^2\log x$. The cancellation of the explicit
coupling in ADM units is a check on the quadrupolar tail term.

In GR the logarithms of the two solutions have opposite signs.
Solving the radial equations at $\order(\omega^2)$ as series in $1/x$, we find
$+\tfrac{107}{210}(\omega\rs)^2\log x$ multiplying the decaying solution
and its negative multiplying the growing solution in both $H_0$ and $K$. The exponents thus shift as $\ell\to\ell-\tfrac{107}{210}(\omega\rs)^2$, in agreement with the worldline counterterms
of Ref.~\cite{Combaluzier2025}. Hence $\gamma_E=-\gamma_Q=-\tfrac{107}{210}(\omega\rs)^2$ per unit of $\log x$.

\paragraph{Invariant running.} Allowing the amplitudes in \eqref{eq:towers} to depend on $r$, we find
\begin{equation}
 \frac{\dd\lambda_2}{\dd\log x}=\beta_\lambda+(\gamma_Q-\gamma_E)\lambda^{(0)}_2,
 \label{eq:running}
\end{equation}
where $\beta_\lambda$ is the logarithm forced in the growing tower at $x^{-3}$. At $\ell=2$, neither term on the right is
unique. Moving an amount $\delta$ between the $x^{-3}$ terms of the two towers shifts $\lambda^{(0)}_2\to\lambda^{(0)}_2-\delta$
and $\beta_\lambda\to\beta_\lambda+(\gamma_Q-\gamma_E)\delta$. Their sum is unchanged.
Let $g_E=-107/210$ denote the GR coefficient of $\wh^2$ in $\gamma_E$. After subtracting
the change of the tidal amplitude and dividing by the leading coefficient of each field, we obtain
\[
 \frac{\frac25+\epsilon(-2908/7-192g_E)}{12}
 =\frac{-\frac25+\epsilon(19676/35+480g_E)}{-12}
 =\frac{1-794\epsilon}{30}.
\]
The first expression uses $H_0$, and the second uses $K$. Restoring dimensions gives
\begin{equation}
 \frac{\dd\lambda_2}{\dd\log x}=\frac{1}{30}\,(1-794\,\epsilon)\,(\omega\rs)^2,\qquad
 \frac{\dd(\lambda_2\rs^5)}{\dd\log r}=\frac{64}{15}(1-808\,\epsilon)(M\omega)^2M^5,
 \label{eq:runningresult}
\end{equation}
where the shift from $794$ to $808$ follows from $\rs^7=(2M)^7(1-14\epsilon)$.
The static $Q$ at $\ell=2$ has no logarithm at infinity, so the choice of $c_2$ cannot
change the running at this order.

The GR value agrees with the electric quadrupolar kernel of
Ref.~\cite{Combaluzier2025}, proportional to
$i\omega\rs^6-\omega^2\rs^7[\log(\mu\rs)+\dots]$ with $\mu\propto1/r$.
The logarithm in \eqref{eq:runningresult} belongs to the ratio of the two
amplitudes. Subtracting the logarithm of the applied tide is essential
because the cubic interaction already induces a static quadrupole.
Dividing this total running coefficient by \eqref{eq:F2} gives
\eqref{eq:mainratio}.

\subsection{Operator basis and the split of the running}
\label{sec:scheme}

The split \eqref{eq:running} depends on the basis of cubic operators. Operators that differ by Ricci terms are related by
field redefinitions, and these redefinitions also shift the worldline Love coefficient~\cite{WangLehnerMicolSturani2026}.
In four dimensions, the two cubic invariants are related by
\begin{equation}
 C_{ab}{}^{cd}C_{cd}{}^{ef}C_{ef}{}^{ab}=R_{ab}{}^{cd}R_{cd}{}^{ef}R_{ef}{}^{ab}-\tfrac12\,R\,R_{abcd}R^{abcd}+\order(\mathrm{Ric}^2),
 \label{eq:C3Riem3}
\end{equation}
so that $R+\lev C^3$ becomes $R+\lev\,\mathrm{Riem}^3$ under $g_{ab}=(1+\tfrac{\lev}{2}\mathcal K)g'_{ab}$, where $\mathcal K$
is the Kretschmann scalar. For the tidal solution, the linear part of $\mathcal K$ is $-288\,x^{-3}P_2(\cos\theta)$
for $\rs=1$. This shifts $H_0$, $H_2$ and $K$ by $+144\epsilon x^{-3}$. Writing $D_j$ for each field's static $x^j$ coefficient, we find
\begin{equation}
 C^3:\ \ \frac{D_{-3}}{D_2}\Big|_{H_0}=16\epsilon,\ \ \frac{D_{-3}}{D_2}\Big|_{K,H_2}=40\epsilon;\qquad
 \mathrm{Riem}^3:\ \ \frac{D_{-3}}{D_2}\Big|_{H_0,H_2,K}=28\epsilon .
\end{equation}
In the Riemann-cubed basis, all fields agree and give $k_2=448\epsilon=28\lev/M^4$, which is the value of
Ref.~\cite{Cano2025}. The number $28\epsilon$ is a dimensionless amplitude ratio. In the
worldline normalization of Ref.~\cite{WangLehnerMicolSturani2026}, the corresponding electric
coefficient is $c_E=\rs^5\lambda_2^{(0)}/12=14\lev M/3$ at this order. The static
point-particle contribution vanishes in this representative. The decomposition becomes
\begin{equation}
 \frac{1}{\wh^2}\frac{\dd\lambda_2}{\dd\log x}
 =\underbrace{\tfrac1{30}(1-1650\epsilon)}_{\beta_\lambda/\wh^2}
 +\underbrace{\tfrac{107}{105}\,28\epsilon}_{(\gamma_Q-\gamma_E)\lambda_2^{(0)}/\wh^2}
 =\tfrac1{30}(1-794\epsilon).
\end{equation}
The two representatives give the same total running in common units. Because the logarithm of the tidal tower is multiplicative, the shift of the raw
$x^{-3}\log x$ coefficient is $g_E$ times the shift of the static $x^{-3}$ coefficient, and this is precisely what
\eqref{eq:running} subtracts. We checked this directly by recomputing the $\order(\omega^2)$ solution in the new frame. For
the tide normalized as $H_0=12x^2+\dots$, the $x^{-3}\log x$ coefficient shifts by
$-\tfrac{2568}{35}\epsilon=g_E\cdot144\,\epsilon$, and the invariant running is unchanged.

The comparison of the two operator bases requires a common length scale
because the field redefinition changes the horizon area.
Since $\mathcal K=12/(\rs^4 x^6)$ in GR, the areal radius in the
Riemann representative is $\bar r=r(1-3\epsilon/x^6)$ at this order.
Its horizon radius is $\bar r_H=\rs(1-3\epsilon)$, whereas $M$ and
$\kappa_H$ are unchanged. The conformal factor is stationary, regular
at the horizon and approaches unity at infinity~\cite{JacobsonKang1993}.
We keep $\rs$ fixed in the comparison above. Section~\ref{sec:running-dissipation}
gives the conversion to $\bar r_H$.

The metric calculation thus fixes the logarithmic term. Determining the
finite part of the response at $\order(\omega^2)$ would also require a
matching prescription for the local worldline terms.
The static matching of Ref.~\cite{WangLehnerMicolSturani2026} enters only the separation on the
right-hand side of \eqref{eq:running}. The total follows directly from the metric.
\section{A residue relation between running and dissipation}
\label{sec:running-dissipation}

The ingoing condition fixes a horizon flux. Extracting the conservative
logarithm also requires the large-radius expansion of the static solution.
We first compare these operations for a single channel, then evaluate
both in the polar quadrupole.

\subsection{Horizon matching and the logarithm at infinity}
\label{sec:logconditions}

We begin with a decoupled channel whose radial equation has
frequency-independent coefficients,
\begin{equation}
 {\cal L}\Psi=(p\Psi')'-q\Psi=-\wh^2w\Psi,\qquad
 p\sim p_1(x-1),\quad w\sim\frac{w_1}{x-1}.
\end{equation}
Here $q$ is regular at the nonextremal horizon, $p,w\to1$ at infinity, and primes denote
$x$ derivatives. Write $P$ and $D$ for the regular and decaying static solutions,
normalized by $P\sim x^{\ell+1}$ and $D\sim x^{-\ell}$. Their constant Wronskian is
$W=p(PD'-P'D)=-(2\ell+1)$. The indicial equation gives $\sigma=\sqrt{w_1/p_1}$. Identifying
$\sigma$ with $1/(2\kappa_H\rs)$ requires the master field to have the
same ingoing phase as the metric. In the rescaled polar equation of
appendix~\ref{app:master}, $p=f$ and $fw\to1$ at the horizon, so
$p_1=w_1=1$ to the order considered.
Since $D\sim W\log(x-1)/[p_1P(1)]$ at the horizon, the ingoing factor
$(x-1)^{-i\wh\sigma}$ fixes the coefficient of $D$ in $P+c_{\rm in}D$ to
\begin{equation}
 c_{\rm in}=-\frac{i\wh\sigma p_1 P(1)^2}{W}
           =-\frac{i\wh}{\sigma W}\Res_1(wP^2) .
\end{equation}

The same pair of static solutions determines the logarithm at large
radius. At second order in frequency, variation of parameters gives the
particular solution
\begin{equation}
 y=\frac{\wh^2}{W}\left(P\int^x wPD\,\dd x-D\int^x wP^2\,\dd x\right).
\end{equation}
The logarithm multiplying $P$ rescales the applied tide and its static response together.
It cancels in their ratio. To extract the remaining logarithm locally, we assume
that $P$, $D$ and $w$ admit Laurent expansions without logarithms at infinity.
The coefficient of $D\log x$ in the ratio is then
$B=-\wh^2[x^{-1}](wP^2)/W$. If, in addition, $wP^2\,\dd x$ is meromorphic on the
Riemann sphere, the residue theorem gives
\begin{equation}
 B=-\frac{\wh^2}{W}\sum_{x_i\ {\rm finite}}\Res_{x_i}(wP^2)
 =\wh\sigma\,\frac{c_{\rm in}}{i}
 -\frac{\wh^2}{W}\sum_{\substack{x_i\ {\rm finite}\\x_i\ne1}}\Res_{x_i}(wP^2).
 \label{eq:residue-identity}
\end{equation}
The term proportional to $c_{\rm in}$ follows from matching to a static mode
of fixed tidal amplitude. This normalization requires the exterior solution.
In particular, the near-horizon index by itself does not determine $P(1)$.
When the integrand has a branch cut, a contour deformation also picks up
its discontinuity. A term $x^{-1}\log x$ in the integrand, for instance,
produces $\tfrac12\log^2 x$. The cubic static solutions for $\ell=3,4$
contain logarithms and dilogarithms. We use the Wronskian for their
absorption and restrict the cubic residue sum to $\ell=2$.

\subsection{Relation to the residue formula of Garcia-Saenz}
\label{sec:gs}
The first equality in \eqref{eq:residue-identity} follows from the
residue argument in eqs.~(4.6)--(4.8) of
Ref.~\cite{GarciaSaenz2026}. Two conventions matter for the comparison.
First, the inverse radius of that work is $z=2M/r=\rho/x$ with
$\rho=2M/\rs=1+2\epsilon$ here. Second, its static growing solution
$U_g$ has zero coefficient at $z^\ell$ in the pure-power basis.
Our horizon-regular solution instead defines
$U(z)=\rho^{-\ell-1}P(\rho/z)=U_g+\mathcal K_0 U_d$,
where $U_d\sim z^\ell$. For $\ell\ge1$, the expansions assumed in
section~\ref{sec:logconditions} give the following
coefficient of $(2M\omega)^2\log r$ in the master response
\begin{equation}
 \widetilde\alpha_1=\alpha_1+2\gamma_1\mathcal K_0
 =\frac{1}{2\ell+1}\Res_{z=0}
 \left[\frac{w(\rho/z)U(z)^2}{z^2}\right]
 =\frac{[x^{-1}](wP^2)}{(2\ell+1)\rho^{2\ell+3}} .
 \label{eq:gs}
\end{equation}
Here $\alpha_1$ and $\gamma_1$ are the residues obtained by replacing
$U^2$ by $U_g^2$ and $U_gU_d$, respectively, with the same prefactor.
The $U_d^2$ term is regular at $z=0$. A shift $U_g\to U_g+cU_d$ changes
$\alpha_1$ by $2c\gamma_1$ and $\mathcal K_0$ by $-c$,
as in eqs.~(B.10)--(B.11) of Ref.~\cite{GarciaSaenz2026}.
The static coefficient $\mathcal K_0$ refers to the master field in this
basis. Converting the static metric Love number requires a separate
choice of local terms.

For the Schr\"odinger equation of Ref.~\cite{GarciaSaenz2026}, the weight
in \eqref{eq:gs} is $1/\sqrt{fg}$ in that paper's notation. Here the
rescaled polar equation has $w=1/f+\epsilon w_2$. A reduction of the
residue sum to horizons alone, as in eq.~(4.8) of Ref.~\cite{GarciaSaenz2026}, uses a vanishing
residue at $z=\infty$ and the absence of other contributing poles.
In the cubic problem $z=\infty$ corresponds to $x=0$ and contributes at
first order. The residue at $z=0$ in \eqref{eq:gs} instead probes spatial
infinity. We evaluate the two contributions below.

\paragraph{From the master field to the metric.}
For the polar sector the static Zerilli variable is proportional in GR to
\begin{equation}
 x\left[K+\frac{2f}{L-2+3/x}\left(H_2-xK'\right)\right].
\end{equation}
If $K$ and $H_2$ have the same leading term $b x^j$ in a homogeneous branch, the expression
in brackets starts with $b x^j T_j$, where $T_j=1+2(1-j)/(L-2)$. The two powers are
$j=\ell$ and $j=-\ell-1$. The contribution of a decaying admixture to the metric ratio is thus
\begin{equation}
 \Delta\lambda_{\rm met}
 =\frac{T_\ell}{T_{-\ell-1}}\Delta\lambda_\Psi
 =\frac{\ell(\ell-1)}{(\ell+1)(\ell+2)}\Delta\lambda_\Psi .
 \label{eq:metricfactor}
\end{equation}
This relation converts the dissipative admixture and the logarithm after the common tidal factor
has been divided out. A local finite term at the resonant power must be treated separately.
For the cubic quadrupole the leading large-$x$ map is unchanged. Substitution of $K$ and the
constraint for $H_1/\omega$ into the definition in appendix~\ref{app:master} recovers the
unit-normalized master solution through first order in $\epsilon$.

\subsection{Schwarzschild multipoles and the cubic quadrupole}

\paragraph{General relativity.}
For the Regge--Wheeler equation $p=f$ and $w=1/f$.
The regular solutions at $\ell=2,3,4$ are $x^3$, $x^3(6x-5)/6$ and
$x^3(28x^2-42x+15)/28$. Only the horizon contributes to the sum.
In the polar sector the quadrupolar solution is
$P=x(4x^3+6x^2-3)/(4x+3)$. The extra pole at $x=-3/4$
has zero residue, as shown below. The unit horizon residue gives
$B=\wh^2/5$ in the master field and $\wh^2/30$ in the metric.

The residue at the additional Zerilli pole vanishes for every polar
multipole. To see why, set $n=(L-2)/2$ and $x_0=-3/(2n)$.
In the equation $(fP')'-V_{\rm Z}P=0$,
\begin{equation}
 V_{\rm Z}=\frac{2(2n+3)}{3(x-x_0)^2}+\frac{2n}{3x^2}+\frac{1}{x^3}.
\end{equation}
The coefficient of the double pole is $2f(x_0)$, and the simple pole is absent.
Writing $P=a_*/(x-x_0)+b_*+\dots$ and comparing terms of order $(x-x_0)^{-2}$ yields
$2f(x_0)b_*=f'(x_0)a_*$. Hence
\[
 \Res_{x_0}(P^2/f)=\frac{2a_* b_*}{f(x_0)}
 -\frac{a_*^2 f'(x_0)}{f(x_0)^2}=0 .
\]
To exclude further contributions, recall that $H=P_\ell^2(2x-1)$
contains the factor $x(x-1)$, so
$K_{\rm GR}[H]$ is polynomial. The static Zerilli field is therefore
$\order(x)$ at the origin and has no other possible finite pole besides
$x_0$. This leaves only the horizon in the residue sum for $P^2/f$.
Normalizing the leading power of $P$ to unity gives
\begin{equation}
 P(1)=\frac{(\ell-2)!(\ell+2)!}{(2\ell)!},\qquad
 \left.\beta_\ell^{\rm dyn}\right|_{\rm GR}
 =F_\ell^{\rm GR}
 =\frac{(\ell-2)!(\ell+2)!(\ell!)^2}{(2\ell)!(2\ell+1)!},
 \quad \ell\ge2 .
 \label{eq:grall}
\end{equation}
This recovers the Schwarzschild relation~\cite{Combaluzier2025,GarciaSaenz2026}
directly in the polar variables. Here $\beta_\ell^{\rm dyn}$ is defined
by the coefficient of $\wh^2\log x$ in the metric response.
The companion calculations give the normalization explicitly.
For $\ell=3,4$ we find $1/840$ and $1/17640$, respectively.

The electric quadrupole allows a direct comparison with the normalization
used in eq.~(15) of Ref.~\cite{Solon2026}, which gives
\[
 \frac{\overline F_{2,2}}{4\pi\rs^5}
 =\frac{1}{90}\left[i\wh+\wh^2\log(R/\rs)\right]+\order(\wh^3)
\]
at fixed scale $R$ in the scheme-independent part of the response.
Here $\eta=i\wh$ and $t=\log(\rs/R)$ in that reference. Comparing the
linear term with \eqref{eq:grall} fixes a factor of three between this
normalization and ours. The same factor converts the coefficient of
$\log R$ to $1/30$. This comparison concerns the scale derivative, so a
constant rescaling of $R$ drops out. The long-range correction to $t$
starts at order $\wh$ and first affects the response at order $\wh^3$.

\paragraph{Cubic gravity.}
For the quadrupole, write the unrescaled solution of appendix~\ref{app:master} as
$P_0+\epsilon P_1$. In the rescaled equation,
$P=P_0+\epsilon(P_1+R_2P_0/2)$ and $w=1/f+\epsilon w_2$.
The coefficient of $\epsilon$ in the integrand is
\begin{equation}
 I_1(x)\equiv\frac{2P_0P_1+R_2P_0^2}{f}+w_2P_0^2
 =-\frac{74}{x-1}-\frac{720}{x}+\mathcal R(x),\label{eq:I1}
\end{equation}
where the rational remainder $\mathcal R$ has zero residues at every finite pole.
In particular, $2P_1(1)+R_2(1)=148/7-4662/49=-74$. The complete residues are
\begin{equation}
 \Res_1(wP^2)=1-74\epsilon,\qquad
 \Res_0(wP^2)=-720\epsilon,\qquad \Res_{-3/4}(wP^2)=0 .
 \label{eq:cubic-residues}
\end{equation}
At fixed $\rs$ the horizon residue gives $30F_2$ and the sum gives
$30\beta_2^{\rm dyn}$. The extra pole of the Zerilli variable has zero
residue in both theories. The cubic correction instead introduces inverse
powers in the static mode and in the radial weight. Together they leave a
simple-pole coefficient $-720$ at $x=0$ after the horizon term has been
removed. We use the term \emph{bulk} for this remainder.

\paragraph{A calculation confined to the exterior.}
One can recover both numbers directly from $\delta V_2$ and $w_2$
without continuing the solution through the horizon. Write the rescaled
regular field as $P=P_0(1+\epsilon\zeta)$, where $P_0$ is the GR solution
above. Subtracting the GR equation gives
\begin{equation}
 (fP_0^2\zeta')'=\delta V_2P_0^2,\qquad
 \zeta(x)=-\int_x^\infty\frac{\dd t}{f(t)P_0(t)^2}
                 \int_1^t\delta V_2(s)P_0(s)^2\,\dd s .
 \label{eq:exterior}
\end{equation}
Regularity sets the inner integration constant to zero. The outer
limit fixes the growing amplitude. The inner integral cancels the
zero of $f$ at the lower endpoint, and $\zeta'=\order(x^{-2})$ at infinity.
The integrals give $\zeta(1)=-37$. Since $w_2$ is finite at the
horizon and $P_0(1)=1$, the correction to the horizon residue is $-74$.
At the other endpoint,
\[
 [x^{-1}]\left(\frac{2\zeta P_0^2}{f}+w_2P_0^2\right)
 =-\frac{681803}{1024}-\frac{131253}{1024}=-794 .
\]
The two summands refer to this master variable. Subtracting the horizon
correction from their sum gives $-720$. The pole at $x=0$ in
\eqref{eq:cubic-residues} thus encodes a difference determined entirely
on $x\ge1$. No assumption about the effective theory at the central
singularity enters this calculation.

We can check the conversion to ADM units directly. For $\ell=2$ and
$\rho=1+2\epsilon$, \eqref{eq:gs} gives
$\widetilde\alpha_1=(1-794\epsilon)/(5\rho^7)=(1-808\epsilon)/5$
to first order. The factor $1/6$ in \eqref{eq:metricfactor} converts
this to the coefficient of $(2M\omega)^2\log r$ in
$\lambda_2\rs^5/(2M)^5$, as in \eqref{eq:runningresult}.
The companion calculation evaluates $\alpha_1$, $\gamma_1$ and
$\mathcal K_0$ separately by a Frobenius expansion. This also checks the
static shift in \eqref{eq:gs}.

\subsection{What sets the ratio of running to absorption?}

We first examine how the horizon and exterior contributions transform
under a change of master variable. We restrict attention to rational,
perturbatively invertible transformations that preserve the ingoing
boundary condition and the physical normalization at infinity. For
$\widetilde\Psi=\Psi+\epsilon b\Psi'$ one has $\widetilde w=w+\epsilon(wb)'$
and the same Wronskian through this order. Hence
$\widetilde w\widetilde P^2-wP^2=\epsilon(wbP^2)'$.
A rational derivative has zero residue at every pole. A multiplicative rescaling with the
corresponding transformed weight leaves the integrand unchanged. The split in
\eqref{eq:cubic-residues} is invariant under these transformations.
For example, $b=f/x^5$ adds $(P_0^2/x^5)'$ to $I_1$.
The integrand at a given radius changes even though both endpoint
coefficients are preserved. The extended calculation gives the
finite-radius subtraction explicitly.

The decomposition in \eqref{eq:running} depends on the static reading.
For $H_0$ in the $C^3$ representative, $\lambda^{(0)}_2=16\epsilon$ and
\[
 \frac{\beta_\lambda}{\wh^2}=\frac{1}{30}\left(1-\frac{8982}{7}\epsilon\right),
 \qquad \frac{(\gamma_Q-\gamma_E)\lambda^{(0)}_2}{\wh^2}
 =\frac{1}{30}\frac{3424}{7}\epsilon .
\]
Their sum again gives $(1-794\epsilon)/30$.

\paragraph{Criterion for equality.}
Let $R_H=\Res_1(wP^2)$ and $R_{\rm ext}=[x^{-1}](wP^2)-R_H$.
These definitions use only the two local expansions of the same normalized
static field. For $R_H\ne0$, suppose that the dissipative and logarithmic
admixtures have the same conversion factor to metric units. Then
\begin{equation}
 \frac{\beta_\ell^{\rm dyn}}{F_\ell}
 =\frac{B}{\wh\,c_{\rm in}/i}
 =\sigma\left(1+\frac{R_{\rm ext}}{R_H}\right).
 \label{eq:criterion}
\end{equation}
Here we assume the expansions of $P$, $D$ and $w$ specified in
section~\ref{sec:logconditions}.
The horizon accounts for the entire logarithm when $R_{\rm ext}=0$.
In the meromorphic case this condition allows cancellations among the
other residues. Equality of the response coefficients in horizon-radius
units requires $R_{\rm ext}/R_H=1/\sigma-1$. The two criteria coincide
when $\sigma=1$. The Schwarzschild polar modes have this index. The cubic quadrupole
retains it through first order, but acquires a nonzero $R_{\rm ext}$.

For the quadrupole, we can remove the dependence on the length used to
define the dimensionless frequency by working with the dimensionful
response $\mathcal L_2=\rs^5\lambda_2$ and the surface gravity.
In the overlap region we define
\begin{equation}
 \mathcal C_2\equiv
 2\kappa_H\lim_{\omega\to0}
 \frac{\partial_{\log r}\operatorname{Re}\mathcal L_2}
 {\omega\,\operatorname{Im}\mathcal L_2}
 =2\kappa_H\rs\,\frac{\beta_2^{\rm dyn}}{F_2}
 =1-720\epsilon+\order(\epsilon^2).
 \label{eq:ratioK}
\end{equation}
At fixed ADM mass, \eqref{eq:F2} and \eqref{eq:runningresult} give
$4M\kappa_H(1-808\epsilon)/(1-86\epsilon)$ at this order.
Since $4M\kappa_H=1+2\epsilon+\order(\epsilon^2)$, the same result
follows. This comparison concerns the scale dependence of the response.
It does not assign a local energy flux to the exterior term.

If each representative uses its own areal horizon radius, the
dimensionless coefficients in the Riemann representative are instead
\begin{equation}
 \bar F_2=(\rs/\bar r_H)^6 F_2=\frac{1-56\epsilon}{30},\qquad
 \bar\beta_2^{\rm dyn}=(\rs/\bar r_H)^7\beta_2^{\rm dyn}
 =\frac{1-773\epsilon}{30}.
 \label{eq:unitsR}
\end{equation}
The extra power in the second conversion comes from the extra power
of frequency. The bare quotient becomes $1-717\epsilon$, while
$2\kappa_H\bar r_H=1-3\epsilon$ restores $1-720\epsilon$ in
\eqref{eq:ratioK}. All these equalities hold through first order.
The dimensionful quantities compared here are the absorptive slope
and the scale derivative. The static term itself changes under the
field redefinition.

\paragraph{Thermal interpretation.}
For a scalar on Schwarzschild, Giataganas, Kehagias and Riotto
derive the horizon relation from the static polynomial and the
ingoing flux [eqs.~(4.29)--(4.31) of Ref.~\cite{Giataganas2026}].
Their equilibrium fluctuation--dissipation theorem relates the
symmetrized noise to the absorptive part of a retarded correlator.
Equation~\eqref{eq:ratioK} compares two coefficients of the retarded
gravitational response. Its departure from unity is a property of
radial propagation and matching. It implies no violation of the
thermal relation. We have made no assumption about a thermal state.

\section{The parity-odd operator: electric--magnetic mixing}
\label{sec:odd-mixing}

We isolate terms linear in $\lodd$ by setting $\lev=0$, so $\rs=2M$ in this section.
The parity-odd contribution to the background field equations vanishes on Schwarzschild.
It maps a polar perturbation to an axial source and conversely. Consequently the diagonal
dissipation numbers receive no first-order correction from this operator.
We set $\rs=1$ in the radial functions and extract the axial response from the
Cunningham--Price--Moncrief combination $\Phi_B=x(h_0'-2h_0/x+i\omega h_1)$.
Let $u^\mu$ be the four-velocity of a static observer in the exterior.
With the dual defined in \eqref{eq:action}, we use
\[
 \mathcal E_{\mu\nu}=C_{\mu\alpha\nu\beta}u^\alpha u^\beta,\qquad
 \mathcal B_{\mu\nu}=-\widetilde C_{\mu\alpha\nu\beta}u^\alpha u^\beta .
\]
We take $\epsilon_{\theta\phi}=\sin\theta$ on the unit sphere.
The first index of $k_\ell^{EB}$ labels the applied tide. For unit coefficients of the
homogeneous GR branches, the linearized Weyl tensor gives $B^{\rm tide}=-3E^{\rm tide}$
for $h_0\sim x^3$ versus $H_0\sim x^2$, and $B^{\rm resp}=2E^{\rm resp}$ for
$h_0\sim x^{-2}$ versus $H_0\sim x^{-3}$. In a sourced polar solution we must project
both the temporal and the spatial metric perturbations.

\subsection{Electric tide, magnetic response}

We take $H_0^{\rm tide}=12x(x-1)$ and write $h_i=h_i^{(0)}+\omega h_i^{(1)}+\dots$.

For a static polar GR tide with $m=0$ and $\ell=2$, the $t\phi$ equation reduces to
$x^6(x-1)h_0''-2x^4(3x-1)h_0=864\,\epsilon_o(2x-1)(x-1)$.
Regularity at the horizon and the absence of an applied axial tide select
$h_0^{(0)}=-48\epsilon_o(x-1)(3x-1)/x^4$. Its resonant $x^{-2}\log x$ coefficient vanishes, so the static mixing does not
run, and we obtain
\begin{equation}
 k^{EB}_2=-384\,\epsilon_o=-24\,\frac{\lodd}{M^4},
\end{equation}
in agreement with Ref.~\cite{Cano2025}. This comparison checks the normalization
of the two tidal amplitudes.

The dissipative contribution appears at first order in frequency.
At this order the $r\phi$ equation determines $h_1$ algebraically,
while the polar perturbations source the $t\phi$ equation. We set the applied axial tide to zero and require both
$h_0e^{i\omega r_*}$ and $(h_1-h_0/f)e^{i\omega r_*}$ to be
analytic at $x=1$. The solution is
\begin{align}
 h_0^{(1)}&=-i\,h_0^{(0)}\log\!\Big(1-\frac1x\Big)+\frac{i\epsilon_o}{35x^5}\big(504x^3+5376x^2-3960x+180\big),\\
 h_1^{(1)}&=-12i\,\epsilon_o\,\frac{36x^3-38x^2-12x+9}{x^3(x-1)}.
\end{align}
The unused $\theta\phi$ equation and the second horizon condition
are both satisfied. The coefficient
$[\Phi_B^{(1)}]_{x^{-2}}=-288i\epsilon_o/5$ has no accompanying
logarithm. Hence
\begin{equation}
 k^{EB}_2(\omega)=-24\,\frac{\lodd}{M^4}\Big(1-\frac{i\omega M}{5}\Big)
 +\order\big((\omega M)^2\big).
\end{equation}

At second order in frequency the mixed response begins to run.
The $t\phi$ equation gives
$[\Phi_B^{(2)}]_{x^{-2}\log x}/\epsilon_o=-22368/35$.
The corresponding static coefficient is $576$ per unit $\epsilon_o$.
Subtracting the tidal logarithm gives
$-\tfrac23(-22368/35-576g_E)=1152/5$ in units of $\epsilon_o\wh^2$. Hence
\begin{equation}
 \frac{\dd k^{EB}_2}{\dd\log r}=\frac{288}{5}(\omega M)^2\frac{\lodd}{M^4},\qquad
 k^{EB}_2=-24\frac{\lodd}{M^4}\Big[1-\frac{i\omega M}{5}-\frac{12}{5}(\omega M)^2\log\frac{r}{r_0}+\dots\Big].
\end{equation}
Here the ellipsis includes a finite term of order $(M\omega)^2$.
The derivative is the combination $\beta^{\rm mix}+(\gamma_B-\gamma_E)k^{EB}_2(0)$.
The decaying axial GR solution has $\gamma_B=\gamma_Q=107\wh^2/210$.
Consequently $\beta^{\rm mix}=\tfrac{1088}{7}(\omega M)^2\lodd/M^4$.

\subsection{Magnetic tide, electric response}

We restrict the reverse calculation to zero frequency. In this channel a magnetic tide
$h_0=\delta_B\,x^2(x-1)$ sources the polar sector at $\order(\epsilon_o)$
through the same cross terms that appear in the axial equations. Regularity and the absence of an applied polar tide give
\begin{equation}\begin{gathered}
 H_0=\epsilon_o\delta_B\Big(\frac{36}{x^3}+\frac{36}{x^4}-\frac{108}{x^5}\Big),\qquad
 H_2=\epsilon_o\delta_B\Big(-\frac{108}{x^3}+\frac{828}{x^4}-\frac{756}{x^5}\Big),\\
 K=\epsilon_o\delta_B\Big(-\frac{108}{x^3}-\frac{126}{x^4}+\frac{216}{x^5}\Big),
\end{gathered}\end{equation}
with $H_0(1)=H_2(1)=-36\epsilon_o\delta_B$.

The electric part of the Weyl tensor depends on both the temporal and
spatial components of this perturbation. To evaluate it, we set
$U=x^{-3}P_2(\cos\theta)$ and write the leading response in asymptotically
Cartesian coordinates as
$h_{tt}=-A_*U$, $h_{ij}=B_*U\delta_{ij}$, since $H_2$ and $K$ have the same leading
coefficient. In units of $\epsilon_o\delta_B$, $(A_*,B_*)=(36,-108)$.
Using $\nabla^2U=0$ in the exterior, we obtain
\begin{equation}
 R_{0i0j}=\frac{A_*}{2}\partial_i\partial_jU,\qquad
 R_{ij}=-\frac{A_*+B_*}{2}\partial_i\partial_jU,\qquad
 C_{0i0j}=\frac{A_*-B_*}{4}\partial_i\partial_jU .
 \label{eq:Wprojection}
\end{equation}
Here $R_{00}=R=0$ at the order displayed. Corrections from the Schwarzschild background
enter one power later in $1/x$. A unit GR response has $(A_*,B_*)=(1,-1)$.
The electric amplitude in this normalization is therefore $(A_*-B_*)/2=72$.
For the applied amplitudes $B^{\rm tide}=-3\delta_B$ and $E^{\rm tide}=12$, we obtain
\begin{equation}
 \frac{E^{\rm resp}}{B^{\rm tide}}=\frac{72}{-3}\epsilon_o
 =\frac{2(-144)}{12}\epsilon_o=\frac{B^{\rm resp}}{E^{\rm tide}} .
\end{equation}
Thus the static quadrupole satisfies
\begin{equation}
 k^{BE}_2(0)=k^{EB}_2(0)=-384\epsilon_o=-24\frac{\lodd}{M^4}.
 \label{eq:oddstatic}
\end{equation}
Reading $H_0$ alone would give $36/(-3)=-12$ per unit $\epsilon_o$. This metric
coefficient contains a local contribution at the same radial power as the induced moment.
The Weyl result agrees with the mixing coefficient in table~1 of Ref.~\cite{Cano2025}.

The origin of the local contribution becomes clear when we express the
parity-odd interaction in terms of the Riemann tensor. Defining
$\mathcal P=C_{abcd}\widetilde C^{abcd}$ and using the four-dimensional
identity $C^{acde}\widetilde C^b{}_{cde}=\tfrac14g^{ab}\mathcal P$, we find
\[
 C^2\widetilde C=\mathrm{Riem}^2\widetilde{\mathrm{Riem}}
 -\tfrac12 R\mathcal P+\order(\mathrm{Ric}^2).
\]
The change to the Riemann representative shifts the metric by
$-\lodd\,\delta\mathcal P\,g_{ab}/2$ at linear order in the tide.
The polar tide gives $\delta\mathcal P=0$, whereas the axial tide gives
$\rs^4\delta\mathcal P=-72\delta_B x^{-3}P_2(\cos\theta)$.
The leading coefficients of $(H_0,H_2,K)$ thus change according to
\[
 (36,-108,-108)+36(1,1,1)=(72,-72,-72).
\]
The common shift cancels from \eqref{eq:Wprojection}.

To see how boundary terms enter the comparison of the two static responses,
we write the linearized field operator as $L=L_{\rm GR}+\epsilon_o C$,
where $C$ is its off-diagonal part per unit coupling. For unit metric tides
$T_E,T_B$, we define the overlap integrals $I_f$ and $I_r$ by integrating
$T_B\cdot C[T_E]$ and $T_E\cdot C[T_B]$, respectively, with the background
measure per unit time and azimuth. Integrating the GR equations by parts
then gives the two boundary projections
\begin{equation}
 \omega_B r_B=-\epsilon_o I_f,\qquad
 \omega_E r_E=-\epsilon_o I_r ,
 \label{eq:reciprocity}
\end{equation}
where $\omega_E$ and $\omega_B$ are the GR bilinear pairings of each tide with its
unit decaying branch. The projections include any local term at the response power.
For $\ell=2$, $\omega_E=2$, $\omega_B=-12$, and the two radial integrands are
$-864(x-1)(2x-1)/(5x^4)$ and half that value. Integration from one to infinity gives
$I_f=-144$ and $I_r=-72$. These reproduce $r_B=-12\epsilon_o$ and $r_E=36\epsilon_o$
in the original metric variables. Self-adjointness for compactly supported variations
allows a surface term for growing tides. The difference of the two integrals does
not establish an asymmetry of the curvature response.

For $\ell=3$ the integrals also contain powers of the upper cutoff $R$.
Subtracting those powers leaves the same coefficient $11520/7$ of $\log R$ in each
direction. With $\omega_B=-24$, $\omega_E=2$ and the GR Weyl factors $-4$ and $3$,
the two logarithmic responses are $1440\epsilon_o/7$ per unit Weyl tide.
In the convention $\dd k/\dd\log r$ this gives $5760\lodd/(7M^4)$,
in agreement with the coefficient of $\log(r/M)$ in
eqs.~(3.5) and (4.21) of Ref.~\cite{Cano2025}. A comparison of finite parts
would also require fixing the finite subtraction and the reference scale.

\section{Slowly rotating black holes}
\label{sec:rotation}

A stationary tide provides a check on the dissipative term found in
section~\ref{sec:dissipation}. For an azimuthal mode $m$ the frequency
seen by the horizon is $-m\Omega_H$ even at $\omega=0$. We test the
resulting prediction through first order in spin for the parity-even
operator, retaining the mixed term $\epsilon a$.

The rotating background follows by adding $g_{t\phi}=a\,\rs\,W(x)\sin^2\theta$
to the static $\order(\epsilon)$ solution at first order in spin. The $t\phi$ field equation then gives
\begin{equation}
 W=-\frac1x-\frac{4\epsilon}{x^7},
\end{equation}
where the homogeneous $1/x$ term defines the dimensionless spin $a$ through $J=a\,M_0\rs$, and the rigid-rotation solution,
proportional to $x^2$, is set to zero. All the background equations are satisfied at $\order(\epsilon a)$, and the horizon
quantities are
\begin{equation}
 \Omega_H\rs=a(1+4\epsilon),\qquad \kappa_H\rs=\tfrac12,\qquad \chi=\frac{J}{M^2}=2a(1-4\epsilon),\qquad
 M\Omega_H=\frac{\chi}{4}(1+10\epsilon).
\end{equation}

On this background we apply the static electric $\ell=2$ tide of
section~\ref{sec:static} with $m=0$ or $m=2$. We solve for the
$\order(a\,\delta)$ fields, where $\delta$ is the tidal amplitude. The spin couples the tide to the polar
$\ell=2$ fields $(H_0^a,H_1^a,H_2^a,K^a)$ and to the axial $\ell=1,3$ fields (only $\ell=3$ for $m=2$). Since $a\to-a$
under time reversal, a conservative $\order(a)$ response can appear only in the T-odd fields, namely $H_1^a$ and the axial
$h_0^a$, while the T-even polar fields can be sourced only through $im$, that is, dissipatively. We obtained the radial
equations from the full field equations, sampled at six values of $\cos\theta$, and solved them exactly with the ansatz
$\sum_nx^n[c_n+d_n\log(x-1)+e_n\log x]/(x-1)^2$.
We use $\mu=\cos\theta$, $Y_{\ell0}=P_\ell(\mu)$ and the unnormalized harmonics
$Y_{22}=3(1-\mu^2)e^{2i\phi}$ and $Y_{32}=15\mu(1-\mu^2)e^{2i\phi}$.
In ingoing coordinates the harmonics are evaluated at $\tilde\phi$ after the radial
phase has been extracted.

\paragraph{Horizon regularity.}
In the ingoing chart $t=v-r_*$, $\phi=\tilde\phi-\Phi(r)$, we take derivatives with respect to $r$,
\begin{equation}
 r_*'=\frac1{\sqrt{AB}},\qquad
 \Phi'=-\frac{a\rs W}{r^2}r_*'=-\frac{aW}{\rs x^2}r_*' .
\end{equation}
This choice cancels the background $g_{r\tilde\phi}$ term even when $A\ne B$.
Expanding $e^{im\phi}=e^{im\tilde\phi}(1-im\Phi)$ supplies a contribution from the
applied tide. Cancellation of the logarithms fixes the polar admixture and excludes
an additional axial decaying solution. For $m=0$, the axial octupole and the
frame-dragged tide cancel the potential pole in $g_{r\tilde\phi}$.

For $m=2$, put $z=x-1$ and set $\rs=1$. After cancellation of the logarithms,
the polar radial component still contains a double pole,
\begin{equation}
 \left.\frac{h_{rr}^{\rm in}}{ia\delta Y_{22}}\right|_{\rm sing}
 =\frac{4+72\epsilon}{z^2}+\frac{144\epsilon}{z}.
 \label{eq:doublepole}
\end{equation}
On $x>1$ we use $h\mapsto h+\mathcal L_\xi g$ with a single nonzero
covector component in the ingoing chart,
\begin{equation}
 \xi_r=ia\delta(2+36\epsilon)\,\frac{Y_{22}}{x^2 z}.
 \label{eq:rotgauge}
\end{equation}
Since $(x^{-2}-1)/z=-(x+1)/x^2$ is regular at $x=1$, the factor $x^{-2}$
preserves the cancellation of the poles in $vr$, $rr$, $r\mu$ and
$r\tilde\phi$. The generator is singular at the horizon. The transformed
perturbation extends smoothly across it.

For a stationary field $\xi^r=B\xi_r$ gives
$\Delta h_{vv}=-BA'\xi_r$. Thus
\[
 \frac{\Delta H_0}{ia\delta}
 =\frac{BA'}{A}\frac{2+36\epsilon}{x^2(x-1)}
 =\frac{2+40\epsilon}{x^5}+\order(x^{-6}).
\]
Without the factor $x^{-2}$ the shift would start at $x^{-3}$. The
choice \eqref{eq:rotgauge} leaves the $x^2$ and $x^{-3}$ coefficients unchanged relative to the exterior
Regge--Wheeler gauge.

One can also remove the dependence on the radial profile explicitly.
Hold the gauges of the spin and the applied tide fixed. In the original
exterior $(t,r)$ chart, let $j_r$ multiply $\partial_A Y_{22}$ in the
polar $h_{rA}$ and let $G$ multiply the trace-free angular tensor harmonic
in $h_{AB}/r^2$. With $\rs=1$ the stationary combination
\begin{equation}
 \mathcal H_0=H_0-\frac{BA'}{A}
             \left(j_r-\frac{x^2}{2}G'\right)
 \label{eq:spincomp}
\end{equation}
is the temporal component of the polar gauge invariant of
Ref.~\cite{MartelPoisson2005}, divided by $-A$. The bracket shifts by
the radial gauge amplitude and cancels $\Delta H_0$ for either profile.
It vanishes in the exterior Regge--Wheeler gauge. This check applies to
transformations at order $a\delta$ with lower-order gauges fixed.

\paragraph{Dissipative response ($m=2$).} The polar fields contain a decaying term
$H_0^a\supset-\tfrac{4i}{5}(1-70\epsilon)\,a\delta\,x^{-3}$ for $H_0^{\rm tide}=12\delta x^2+\dots$, with no
$x^{-3}\log x$ term. Normalized by the tide, it gives
\begin{equation}
 \lambda_2^{\rm rot}=-\frac{i\,m\,a}{30}(1-70\epsilon)=\frac{i\tilde\omega\rs}{30}(1-74\epsilon)\Big|_{\tilde\omega=-m\Omega_H},
 \qquad
 \lambda_2^{\rm rot}\rs^5=-\frac{8}{15}\,i\,m\,\chi\,M^5(1-76\epsilon),
 \label{eq:Frot}
\end{equation}
where the frequency substitution has been tested at $\omega=0$.
For $m=2$ the particular solution contributes $296i/5$ to the order-$\epsilon a\delta$
coefficient of $x^{-3}$. The admixture fixed by the horizon condition brings it to $56i$.
For $m=0$, the first-order polar response vanishes.

\paragraph{Axial octupole induced by a stationary quadrupole.}
For $m=0$, in units of $\rs$, the radial function is
\begin{equation}
 \begin{split}
 \frac{h_0^{a,3}}{a\delta}={}&2-\frac{4}{5x}
 +\frac{4\epsilon}{35x^7}\big(35x^7-28x^6-1640x^4+3515x^3\\
 &\hspace{39mm}{}-2526x^2+861x-28\big).
 \end{split}
\end{equation}
The GR part has no $x^{-3}$ term. In the exterior Regge--Wheeler gauge we find
\begin{equation}
 \frac{[h_0^{a,3}]_{x^{-3}}}{[H_0^{\rm tide}]_{x^2}}
 =-\frac{328}{21}\epsilon a=-\frac{41}{84}\chi\frac{\lev}{M^4}.
 \label{eq:radialrot}
\end{equation}
For $m=2$, the angular normalization specified above gives one third of the same radial function.
The absence of an $x^{-3}\log x$ term removes any dependence on a logarithmic scale.
It does not fix the finite separation between the applied field and the induced moment.
For an isolated stationary source in asymptotically Cartesian, mass-centred coordinates,
the current octupole contributes
$-2S_3\sin^2\theta\,P'_3(\mu)/(3r^3)$ to $g_{t\phi}$
in the convention of Refs.~\cite{Thorne1980,CanoEtAl2022}.
Here the applied quadrupole grows in the overlap region. Identifying a current moment
would require subtracting that field and matching the coordinates and angular
normalization~\cite{PaniEtAl2015}. We therefore quote the radial coefficient in
the stated gauge and leave the extraction of $S_3$ open.

We exclude the axial dipole from the tidal response because it mixes with
a change in angular momentum. The stationary calculation tests the term
linear in spin. A frequency-dependent tide on the rotating
background, higher powers of the spin~\cite{FernandesKerrEFT2026} and
spin corrections to parity mixing require separate calculations.

\section{Post-Newtonian orders in a nonspinning inspiral}
\label{sec:gw-phase}

Consider a quasicircular binary with individual ADM masses $m_A$, total mass
$M_{\rm tot}$ and mass fractions $X_A=m_A/M_{\rm tot}$. For the dominant
harmonic at gravitational-wave frequency $f$, write $u=(\pi M_{\rm tot} f)^{1/3}$,
so that $\omega m_A=2X_Au^3$. With $\epsilon_A=\lev/(16m_A^4)$,
\eqref{eq:F2} gives the dissipative quadrupole
\begin{equation}
 Q^{\rm diss}_{ij}=\frac{32}{45}m_A^6(1-86\epsilon_A)
 \dot{\mathcal E}_{ij}.
 \label{eq:heating}
\end{equation}
This reproduces the GR normalization of Ref.~\cite{Poisson2004} and changes
the coefficient of the leading electric heating term at fourth
post-Newtonian order (4PN)~\cite{Balivada2026}.

The leading static electric tide enters the phase at 5PN~\cite{FlanaganHinderer2008,Hinderer2008}. By
\eqref{eq:convert} and \eqref{eq:runningresult}, the cubic correction to
the logarithmic part of the individual Love number is
\begin{equation}
 \delta k_{2,A}^{\log}
 =-\frac{32}{15}\,808\epsilon_A(2X_Au^3)^2\log(r/r_0).
 \label{eq:phasek}
\end{equation}
The extra factor $u^6$ places this term at formal order 8PN. A change
in $r_0$ shifts a finite term at the same order. A scale-independent
phase requires matching to propagation effects and treating the frequency
dependence of the response in both the energy and the flux. Section~10
of the extended calculations illustrates this dependence for equal masses.
Comparisons with full waveforms~\cite{YangKhera2026} or with absorption in
eccentric, precessing binaries~\cite{AlvaroDiazMorras2026} would require
a common orbital model and matching prescription.
\section{Discussion}
\label{sec:discussion}

The polar quadrupole in cubic gravity distinguishes two properties of
Schwarzschild that enter the relation between absorption and running.
The ingoing index is unchanged in horizon-radius units, yet the ratio of
the logarithmic and dissipative coefficients shifts by $-720\epsilon$.
The reason is visible in the exterior equation. Absorption measures the
horizon amplitude of a mode with a fixed applied tide. The logarithm
samples the coefficient of $1/x$ in the radial weight times the square
of that mode. In GR the horizon pole accounts for this coefficient in
full. The cubic terms change the horizon contribution by $-74\epsilon$
and the full coefficient by $-794\epsilon$ in the same normalization.

The residue calculation extends the use of the large-distance formula of
Ref.~\cite{GarciaSaenz2026} to a polar equation with a corrected frequency
weight. The direct metric calculation gives the same result after removal
of the logarithm of the applied tide. This agreement distinguishes the
additional exterior contribution from a shift of the static Love number.
A change of operator basis redistributes terms in \eqref{eq:running},
while the ratio \eqref{eq:ratioK} is unchanged under the transformations
examined here.

In the Schwarzschild solution of Ref.~\cite{Solon2026} the leading
absorptive term and the first logarithm share one normalization. A change
of that normalization alone would leave their ratio unchanged. The cubic
quadrupole instead changes the static radial field and the frequency
weight. Their contribution to \eqref{eq:criterion} is already present
in the near zone, before the long-range propagation terms in the
Schwarzschild response enter. Our calculation fixes this leading
difference without assuming an all-orders form for the cubic theory.

For the parity-odd coupling, a local conformal term alters the response
read from the temporal metric component. The two static quadrupolar
responses agree after projection onto the Weyl tensor. The common
octupolar logarithm survives subtraction of the power divergences.
Our dynamical calculation concerns the magnetic response to an electric
tide. Reciprocity at nonzero frequency remains open.

Two extensions would clarify the range of these results. First, a
calculation with the logarithmic static modes at $\ell\ge3$ would test
how branch cuts enter the relation between the horizon and the exterior.
Second, worldline matching at quadratic order in frequency would fix
the finite terms needed for a full phase calculation. The spin calculation tests only a stationary tide. Near-extremal black
holes and the string regime provide other settings in which the horizon
assumptions deserve separate scrutiny~\cite{CanoDavidEmparanTrezzi2026,EmparanLehnerTrezzi2026}.

\acknowledgments
\paragraph{Use of artificial intelligence.}
The author used \href{https://chatgpt.com/}{OpenAI ChatGPT} (GPT Astra 6.3)
and \href{https://openai.com/codex/}{OpenAI Codex} in December 2026 to
draft and revise the English text, prepare the \LaTeX{} sources, locate
and compare references, and write and run symbolic and numerical checks
in Python. These tools also assisted with the derivations and their
review, including the exterior integration of the polar equation,
the comparison of response normalizations, the gauge transformation
for slow rotation and the scale dependence of the phase estimate.
The author takes responsibility for the calculations, their interpretation
and the contents of this work.

\appendix
\section{Static first-order system and horizon data}
\label{app:static}

This appendix collects the static formulas of Ref.~\cite{Silva2026static} that are used in the dynamical calculation.
We rechecked each of them for this paper (see appendix~\ref{app:verification}).

\paragraph{Radial action.} After the angular integration, the quadratic action of the static polar sector is
$\mathcal L^{\rm radial}_2(L)=\mathcal L^{(0)}_{\rm EH}+\epsilon\big[\mathcal L^{(1)}_{\rm EH}+\rs^4\mathcal L^{(0)}_{C^3}\big]$,
whose three terms are the Einstein--Hilbert action on the Schwarzschild metric, the same action on the corrected
background, and the cubic term on the GR background. Since every angular contraction reduces to $L$ or $L(L-2)$, and no
inverse angular operator appears before the constraints are solved, the coefficients are polynomials in $L$, of degree at
most one in the Einstein sector and at most two in the cubic sector. The complete tables of coefficients are given in
Ref.~\cite{Silva2026static}. The cubic density contains second radial derivatives. At $\order(\epsilon)$, every $H^{(n)}$
with $n\ge2$ in the source is reduced with \eqref{eq:GRtide}, which removes the spurious higher-derivative modes.

\paragraph{Sources of the first-order system.} The sources in \eqref{eq:firstorder} are
\begin{align}
 s_{H,1}={}&\frac{2}{x^7(x-1)^2}\Big[6L^2x^2(x-1)^2+L(-48x^4+105x^3-54x^2-3x)\nonumber\\
 &\hspace{2.2cm}+2x^8-2x^7+x^6+72x^4-192x^3+250x^2-292x+164\Big],\\
 s_{H,2}={}&-\frac{2}{x^7(x-1)}\Big[6L^2x^2(x-1)+L(-48x^3+81x^2-30x)\nonumber\\
 &\hspace{2.2cm}+2x^7-x^6+72x^3-300x^2+454x-239\Big],\\
 s_{H',1}={}&\frac{2}{x^6(x-1)}\Big[3Lx(x-1)(2x+1)+x^7-x^6-12x^3+36x^2-109x+88\Big],\\
 s_{H',2}={}&-\frac{2}{x^6}\Big[3Lx(2x-1)+x^6-12x^2+96x-97\Big],
\end{align}
and the third field is given by
\begin{equation}
 X_2=-X_0+\frac{12[(L+24)x^2-(L+62)x+39]}{x^6(x-1)}H-\frac{12(14x-15)}{x^5}H'.
 \label{eq:X2alg}
\end{equation}

\paragraph{Scalar form.} Since $M_{12}=2-L\neq0$, the first row gives $X_K=-(X_0'-M_{11}X_0-S_1)/(L-2)$, with
$S_i=s_{H,i}H+s_{H',i}H'$. Inserting this expression in the second row and removing $H''$ with \eqref{eq:GRtide}, we obtain
\begin{equation}
 X_0''+\frac{2x-1}{x(x-1)}X_0'-\frac{Lx(x-1)+1}{x^2(x-1)^2}X_0=j_H H+j_{H'}H',
 \label{eq:masterstatic}
\end{equation}
\begin{align}
 j_H={}&-\frac{2}{x^8(x-1)^3}\Big[Lx(x-1)(x^6-120x^2+306x-184)\nonumber\\
 &\hspace{2.2cm}+2x^7+720x^3-2670x^2+3187x-1236\Big],\\
 j_{H'}={}&\frac{2}{x^7(x-1)^2}\Big[-30Lx(x-1)^2+x^7-180x^3+1116x^2-1720x+780\Big].
\end{align}
The Wronskian argument of section~\ref{sec:dissipation} uses $j_{H'}$.

\paragraph{Horizon data.} The residue matrix of the system at the horizon is
\begin{equation}
 \lim_{x\to1}(x-1)M_L(x)=\begin{pmatrix}-1&0\\0&0\end{pmatrix},
\end{equation}
so the homogeneous system has one singular and one regular exponent. In ingoing coordinates, with
$\dd v=\dd t+\dd r/\sqrt{AB}$, the $\dd r^2$ component of the perturbation contains $(H_2-H_0)/B$, so regularity requires
$H_2-H_0=\order(r-\rs)$, that is, $X_2(1)=X_0(1)$ at $\order(\epsilon)$. With $H_{P,\ell}=h_1(x-1)+\order\big((x-1)^2\big)$
and $h_1=-\tfrac12L(L-2)$, the $1/(x-1)$ terms of the first row fix $X_0(1)=12h_1=-6L(L-2)$, and \eqref{eq:X2alg} then
gives $X_2(1)=12h_1=X_0(1)$, so the condition is satisfied automatically. The remaining datum, $X_K(1)$, is free. It changes
only the normalization of the growing tide and is not a response parameter. For $\ell=2$, we have $X_0(1)=X_2(1)=-144$, as
in \eqref{eq:quadrupole}.

\section{GR particular solution at second order in frequency}
\label{app:formulas}

We give the GR part of the $\order(\omega^2)$ particular solution used in
section~\ref{sec:dynlove}. It satisfies $Y_{H_2}=-Y_{H_0}$, and
\begin{align}
 210\,x(x-1)\,Y_{H_0}^{\rm GR}={}&-660x^6-820x^5-360x^4+1818x^3+409x^2-210x\nonumber\\
 &+2520\,x^2(x-1)^2\big[\Li(1-x)+\log x\log(x-1)-\tfrac12\log^2(x-1)\big]\nonumber\\
 &-\big(1284x^4-48x^3-2496x^2+840x+210\big)\log(x-1).
\end{align}
For the angular component the same convention gives
\begin{align}
 Y^{\rm GR}_K={}&-6(2x^2-1)\big[\Li(1-x)+\log x\log(x-1)-\tfrac12\log^2(x-1)\big]\nonumber\\
 &+\frac{214x^3+420x^2+103x-70}{35x}\log(x-1)\nonumber\\
 &+\frac{240x^4+1000x^3+2280x^2+1668x+257}{210}.
\end{align}
The companion calculations give the coefficients of $Y_{H_0}$ and $Y_K$ at first order in
$\epsilon$. The asymptotic logarithms required for the response are displayed in
section~\ref{sec:dynlove}.

\section{Polar master equation at first order in the cubic coupling}
\label{app:master}

We set $\rs=1$ and use the time dependence $e^{-i\omega t}$ and the
background of section~\ref{sec:setup}. To first order in $\epsilon$ the
polar equations reduce to a first-order radial system for $(K,H_1)$.
The constraints determine $H_0$ and $H_2$ algebraically. We checked that the reduced system satisfies all
fifteen projected equations for the polar quadrupole, including the
twelve used in section~\ref{sec:dynlove}. Following the form used in Ref.~\cite{deRhamFrancfortZhang2020}, we take
\begin{equation}
 \Psi=\frac{-x^2K+i\sqrt{AB}\,xH_1/\omega}{(J-2)x+3},\qquad J=\ell(\ell+1),\qquad
 \sqrt{AB}=f\Big(1+\epsilon\,\frac{a_1+b_1}{2}\Big).
\end{equation}
For $\ell=2,3,4$, this variable obeys $\Psi''+c_1\Psi'+c_0\Psi=0$, with $c_1$ independent of $\omega$ and $c_0$ linear in
$\omega^2$. The equation therefore has the Sturm--Liouville form $(p\Psi')'-q\Psi+\omega^2w\Psi=0$, with
$p=f(1+\epsilon R_\ell)$ and rational $R_\ell$. For $\ell=2$, we find
\begin{equation}
 R_2=-\frac{2(40x^7+58x^6+49x^5+49x^4-527x^3+745x^2+1449x+468)}{x^6(4x+3)^2},
\end{equation}
and the static regular solution, normalized to $x^3$, is
\begin{equation}
 \Psi_{\rm reg}=\frac{x(4x^3+6x^2-3)}{4x+3}+\epsilon\,\frac{2(6x^8-9x^6+624x^4-464x^3-183x^2+90x-27)}{x^5(4x+3)}.
\end{equation}
The rescaling $\psi=(1+\epsilon R_\ell/2)\Psi$, with the equation multiplied by $1-\epsilon R_\ell/2$, gives $p=f$,
$q=V_{\rm Z}+\epsilon\,\delta V_\ell$ and $w=1/f+\epsilon w_\ell$. This is the form of Ref.~\cite{Kobayashi2025}, with
$Z^{-2}=1+\epsilon fw_\ell$, so that $Z(1)=1$. We find
\begin{align}
 w_2&=\frac{4(16x^6+56x^5+105x^4+154x^3+779x^2+900x+297)}{x^5(4x+3)^2},\\
 w_3&=\frac{4(100x^6+260x^5+429x^4+598x^3+4367x^2+2196x+297)}{x^5(10x+3)^2},\\
 w_4&=\frac{4(36x^6+84x^5+133x^4+182x^3+1527x^2+436x+33)}{x^5(6x+1)^2},
\end{align}
and
\begin{align}
 \delta V_2&=-\frac{512x^{10}-5760x^9-11072x^8-10336x^7-8232x^6+996409x^5+989082x^4}{x^9(4x+3)^4}\nonumber\\
 &\quad+\frac{784485x^3+1431540x^2+656937x+99144}{x^9(4x+3)^4},\\
 \delta V_3&=\frac{136000x^{10}+382800x^9+443600x^8+423400x^7-21204540x^6}{x^9(10x+3)^4}\nonumber\\
 &\quad+\frac{-30953101x^5+26626338x^4+33708177x^3+11980656x^2}{x^9(10x+3)^4}\nonumber\\
 &\quad+\frac{1799685x+99144}{x^9(10x+3)^4},\\
 \delta V_4&=\frac{39744x^{10}+70992x^9+74448x^8+72360x^7-6461868x^6-352333x^5+6325138x^4}{x^9(6x+1)^4}\nonumber\\
 &\quad+\frac{2910513x^3+515840x^2+41029x+1224}{x^9(6x+1)^4}.
\end{align}
These are the inputs of the residues \eqref{eq:cubic-residues} and of the cross-check with Ref.~\cite{Kobayashi2025} in
section~\ref{sec:dissipation}.

\section{Verification}
\label{app:verification}

We checked the response using the following independent equations and
normalizations.
\begin{itemize}[leftmargin=1.5em]
\item Eliminating $X_K$ from the static system for symbolic $L$ gives \eqref{eq:masterstatic}.
Substituting \eqref{eq:quadrupole} into both rows and the angular constraint gives zero
through first order in $\epsilon$.
\item For $\ell=2,3,4$, the Wronskian result agrees with numerical quadrature of the
full polar potentials. The coefficients of the individual basis potentials provide a
check independent of the cubic linear combination.
\item The Schwarzschild polar solution gives \eqref{eq:grall} for all $\ell\ge2$.
Explicit polynomial substitution for $2\le\ell\le12$ checks the static equation,
the horizon amplitude and the vanishing residue of the additional pole.
\item The two metric fields give the same quadrupolar running after subtraction of the
tidal logarithm. The residues in \eqref{eq:cubic-residues} recover this running
independently. The residue at the additional Zerilli pole vanishes before conversion to metric units.
\item For the static cross response, direct evaluation of the electric and magnetic Weyl
components at large radius provides a check on \eqref{eq:oddstatic}. For $\ell=3$ the
logarithmic coefficients can be compared without choosing finite subtraction constants.
\item For the rotating solution, the logarithms and poles are tested separately in the
ingoing chart. The generator \eqref{eq:rotgauge} cancels the horizon poles
and changes $H_0$ only from $x^{-5}$ onwards at infinity. The
horizon-frequency check in \eqref{eq:Frot} uses $\omega=0$.
\end{itemize}
\paragraph{Data and code availability.}
The input expressions are given here and in the extended calculations.
The accompanying Python programs and reference outputs include exact
checks of \eqref{eq:exterior}, \eqref{eq:unitsR} and \eqref{eq:spincomp}.
An independent match of the static series about the two endpoints
reproduces the linear correction in \eqref{eq:ratioK}.
The tensor tests sample selected exterior radii and angles.
Section~12 of the extended calculations lists the tests and distinguishes
them from the original symbolic reduction. No observational data enter
the analysis.

\end{document}